# Ultrahigh Gain (β≈800) 1200-V GaN-on-GaN HBTs Using Base-Enhancement Techniques Enabled by Mg Annealing

Shumeng Yan[1], Jia Wang[1,*], Simone L. Longato[2], Haitao Wang[1], Xiujian Sun[3], Xin Chen[3], Xigen Li[1], Peirong Yu[1], Yingying Lin[1], Kevin J. Chen[4,5], Matteo Meneghini[2], Qian Sun[3], and Hiroshi Amano[1]

[1] Nagoya University, Nagoya, Aichi, Japan
[2] University of Padova, Padova, Italy
[3] Key Laboratory of Semiconductor Display Materials and Chips, SINANO, CAS, Suzhou, China
[4] The Hong Kong University of Science and Technology, Hong Kong, China
[5] InnoHK Power Semiconductors and Applications Center (PowerSAC), Hong Kong, China
[*] Corresponding author: wang@nagoya-u.jp

***Abstract***—We demonstrate regrowth-free vertical GaN heterojunction bipolar transistors (HBTs) for high-voltage power switching. Selective ex situ annealing with a thin metallic Mg film improves the ohmic contact to the dry-etched p-InGaN base and suppresses surface recombination. The specific contact resistivity after Mg annealing is $3.7 \times 10^{-4}\ \Omega\cdot cm^2$. For GaN-on-GaN HBTs with $100 \times 100\ \mu m^2$ emitters, the peak current gain ($\beta$) increases from 632 to 783. The base–emitter turn-on voltage ($V_{th}$) is 3.1 V at a collector current density of 1 $A/cm^2$. The open-emitter and open-base breakdown voltages are 1200 and 1006 V, respectively. A device with a $40 \times 40\ \mu m^2$ emitter achieves a differential specific on-resistance ($R_{on,sp}$) of 0.85 $m\Omega\cdot cm^2$. Combining this value with the open-emitter breakdown voltage yields a Baliga figure of merit (BFOM) of 1.7 $GW/cm^2$. At 423 K, $V_{th}$ remains above 2.5 V and the peak $\beta$ exceeds 200. These results demonstrate kilovolt-class blocking and high current gain in normally off vertical GaN HBTs without a gate dielectric.

## I. Introduction

Vertical GaN power transistors can support high blocking voltages while allowing the current rating to scale with chip area. Recent advances include vertical fin field-effect transistors (FinFETs) [1], junction field-effect transistors (JFETs) [2], current aperture vertical electron transistors (CAVETs) [3], and trench metal–oxide–semiconductor field-effect transistors (MOSFETs) [4]. FinFETs and trench MOSFETs that use gate dielectrics face challenges related to threshold voltage stability and dielectric reliability at high electric fields and elevated temperatures. Vertical JFETs and CAVETs often require p-GaN regrowth or ion implantation, which adds fabrication steps.

Vertical GaN heterojunction bipolar transistors (HBTs) provide an alternative route to normally off operation [5]. The base–emitter (B–E) p–n junction controls carrier injection, while the reverse-biased base–collector (B–C) junction supports the blocking voltage. This arrangement eliminates the need for a gate dielectric.

For a given collector current ($I_C$), a high common-emitter current gain, $\beta = I_C/I_B$, reduces the required base current ($I_B$) and can lower base-drive losses [6]. Maintaining high gain at high current densities remains challenging for SiC bipolar junction transistors (BJTs) [7] and GaN HBTs [5]. In GaN HBTs, the resistance of the p-type base contact and surface recombination at the dry-etched base can limit performance. Reducing the base thickness or doping concentration to improve carrier transport can compromise the voltage-blocking capability.

Annealing thin p-GaN layers with an ultrathin metallic Mg film has been shown to mitigate plasma-etch damage and improve ohmic contacts [8]. Here, we apply this treatment selectively to the exposed p-InGaN base of vertical GaN double-heterojunction bipolar transistors. We compare devices fabricated on GaN and Si substrates to examine how the gain depends on the base treatment and the quality of the epitaxial layers. We also investigate the effects of emitter geometry on current gain and differential specific on-resistance.

## II. Epitaxial Design and Device Fabrication

The epitaxial layers were grown by metalorganic vapor phase epitaxy on 2-inch GaN and Si substrates [5]. **Fig. 1** shows the calculated band diagram. In the fabricated devices, the In mole fraction rises from 0 to 0.03 across the 65-nm p-InGaN base and falls to 0 across the 25-nm n-InGaN layer on the collector side. **Figs. 2(a)** and **2(b)** show a high-angle annular dark-field scanning transmission electron microscopy (HAADF-STEM) image and energy-dispersive X-ray spectroscopy (EDS) maps, respectively. **Fig. 2(c)** shows the elemental depth profiles obtained by secondary ion mass spectrometry (SIMS).

The threading dislocation densities were $3 \times 10^8\ cm^{-2}$ for GaN-on-Si and $1 \times 10^6\ cm^{-2}$ for GaN-on-GaN. Under 266-nm excitation at 2.11 mW, the GaN-on-GaN structure exhibited stronger photoluminescence (PL) and a longer time-resolved PL decay time than the GaN-on-Si structure (**Fig. 3**). The increase in decay time from 2.8 to 15 ns is consistent with reduced nonradiative recombination. The increase in PL lifetime with excitation power is consistent with saturation of nonradiative recombination centers at high injection levels.

**Fig. 4** summarizes the fabrication process. We etched the emitter mesa to a depth of 95 nm, removing the 80-nm n-AlGaN emitter and 15 nm of the p-InGaN base in the exposed regions. We then formed the beveled collector mesa by photoresist-reflow-assisted etching to a depth of approximately 200 nm. After activating the p-InGaN base, we patterned a 10–15 nm metallic Mg film on the exposed base, annealed it at 550 °C for 5 min in $N_2$, and removed the residual film. We formed Ni/Au and Cr/Au ohmic contacts on the p-type base and n-type emitter, respectively. The Ti/Au collector contact was formed on the backside of the GaN-on-GaN devices and on the front side of the GaN-on-Si devices. **Fig. 5** shows a schematic cross section of the vertical GaN-on-GaN HBT. Atomic force microscopy (AFM) showed little change in the root-mean-square surface roughness after Mg annealing (**Fig. 6**). Low-energy SIMS revealed a near-surface region of enhanced Mg concentration extending approximately 5 nm into the etched base (**Fig. 7**).

## III. Device Characterization

**Fig. 8** compares the current–voltage characteristics of transfer length method (TLM) structures with and without Mg annealing. The untreated contacts exhibited nonlinear behavior, so the corresponding contact resistivity is an apparent value. After Mg annealing, the contacts exhibited linear behavior with a specific contact resistivity of $3.7 \times 10^{-4}$ $\Omega \cdot cm^2$. The turn-on voltages of both junctions decreased. The ideality factors of the B–E and B–C diodes decreased from 9.7 to 2.6 and from 19.3 to 1.4, respectively (**Fig. 9**).

**Figs. 10** and **11** show Gummel plots of the GaN-on-GaN and GaN-on-Si HBTs, respectively. For the GaN-on-GaN HBT with a $100 \times 100$ $\mu m^2$ emitter, Mg annealing increased the peak $\beta$ from 632 to 783. The annealed device exhibited a $V_{th}$ of 3.1 V at a collector current density $J_C = 1$ $A/cm^2$ and an on/off current ratio of $10^{10}$. For the GaN-on-Si HBT, the peak $\beta$ increased from 38 to 195. **Fig. 12** shows how $\beta$ varies with $J_C$ and emitter geometry for the annealed GaN-on-GaN HBTs.

**Figs. 13** and **14** show the output characteristics of devices with a $40 \times 40$ $\mu m^2$ square emitter and a 100-μm-diameter circular emitter, respectively. The differential $R_{on,sp}$, defined as $dV_{CE}/dJ_C$ at fixed $I_B$, was 0.85 $m\Omega \cdot cm^2$ for the square emitter and 1.2 $m\Omega \cdot cm^2$ for the circular emitter. The static $R_{on,sp}$ ($V_{CE}/J_C$) for the square emitter was 1.8 $m\Omega \cdot cm^2$. A comb-emitter HBT with a total emitter area of 0.056 $mm^2$ delivered approximately 1 A (**Fig. 15**).

**Fig. 16** compares simulated electron current density distributions near the exposed base. The simulations suggest that reducing the density of donor-like defects introduced by dry etching suppresses surface recombination in the p-InGaN base and increases $\beta$.

**Fig. 17** shows the reverse-blocking characteristics. The collector–base breakdown voltage with the emitter open ($BV_{CBO}$) was 1200 V. The collector–emitter breakdown voltage with the base open ($BV_{CEO}$) was 1006 V.

**Fig. 18** shows the temperature-dependent Gummel plots. At 423 K, $V_{th}$ remained above 2.5 V and the peak $\beta$ exceeded 200. To evaluate stability under base drive, we increased $I_B$ in steps from 10 μA to 5 mA at a fixed collector–emitter voltage ($V_{CE}$) of 15 V. Each step lasted 60 s. The base–emitter voltage ($V_{BE}$) reached approximately 14 V. The Gummel plots recorded after each step showed little change in $I_C$ or $\beta$ (**Fig. 19**).

**Fig. 20** shows the on-wafer response to a base-voltage pulse. The measured collector-voltage swing was approximately 15 V. The collector current peaked near 25 mA at turn-on and decreased toward 10 mA during the pulse. The expanded traces show the relative timing of the voltage and current transitions.

**Fig. 21(a)** compares GaN HBT gains by substrate [5], [9]–[11]. **Fig. 21(b)** compares specific on-resistance and blocking voltage [1]–[4], [7], [12]–[17]. The SiC superjunction MOSFET achieved 0.63 $m\Omega \cdot cm^2$ at 1170 V [17]. We use the dc gain $\beta = I_C/I_B$. Ref. [10] reports $\Delta I_C/\Delta I_B = 49$ at 3 mA. From the Gummel plot in [18], we estimate $I_C \approx 3.5$ mA at the peak $dI_C/dI_B$ of 80 ($V_{BE} = 13.5$ V). For the FinFET [1], Table I uses 1.0 $m\Omega \cdot cm^2$ for the total area vs. 0.2 $m\Omega \cdot cm^2$ for the fin area. The 5:1 area ratio converts ~25 $kA/cm^2$ to ~5 $kA/cm^2$ for the total area. The SiC BJT blocked 1800 V with either the base or emitter open [7]. The p-GaN HEMT reached 1344 V at 1 μA/mm [16].

For the GaN-on-GaN HBTs, combining $BV_{CBO} = 1200$ V and the lowest differential $R_{on,sp}$ of 0.85 $m\Omega \cdot cm^2$ gives a BFOM of 1.7 $GW/cm^2$. Using $BV_{CEO} = 1006$ V with the same resistance gives 1.19 $GW/cm^2$. Further reductions in emitter-cell size may alleviate current crowding in the thin base, while optimization of the B–C mesa termination may improve the blocking voltage.

## IV. Conclusion

Selective Mg annealing improved the contact to the etched p-InGaN base and increased the peak current gain of GaN-on-GaN HBTs from 632 to 783. The devices exhibited open-emitter and open-base breakdown voltages of 1200 and 1006 V, respectively. The lowest differential specific on-resistance was 0.85 $m\Omega \cdot cm^2$. At 423 K, the peak gain remained above 200 and the turn-on voltage exceeded 2.5 V. The comb-emitter device delivered approximately 1 A, demonstrating the potential for scaling the collector current without epitaxial regrowth or a gate dielectric.

## Acknowledgment

This work was supported by the Japan Science and Technology Agency (JST) under the Adopting Sustainable Partnerships for Innovative Research Ecosystem (ASPIRE) program (Grant No. JPMJAP2311).

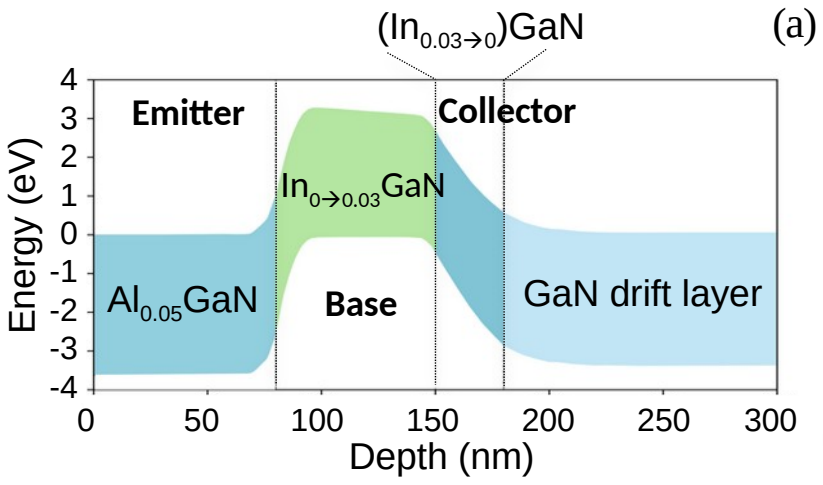

**Fig. 1.** Calculated energy band diagram of the GaN/InGaN HBT. In the p-InGaN base, the In mole fraction increases from 0 on the emitter side to 0.03 on the collector side.

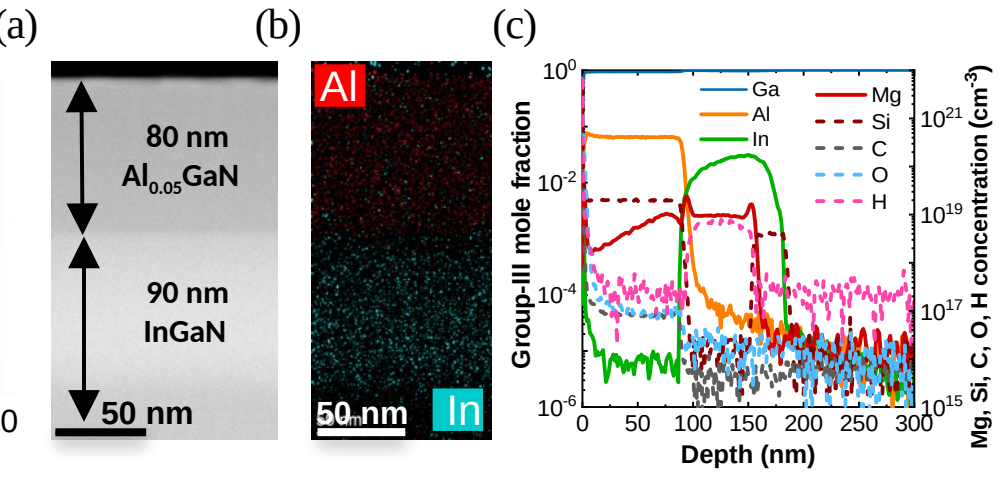

**Fig. 2.** (a) Cross-sectional HAADF-STEM image and (b) EDS maps of Al and In. (c) SIMS depth profiles of the group-III mole fractions and the Mg, Si, C, O, and H concentrations.

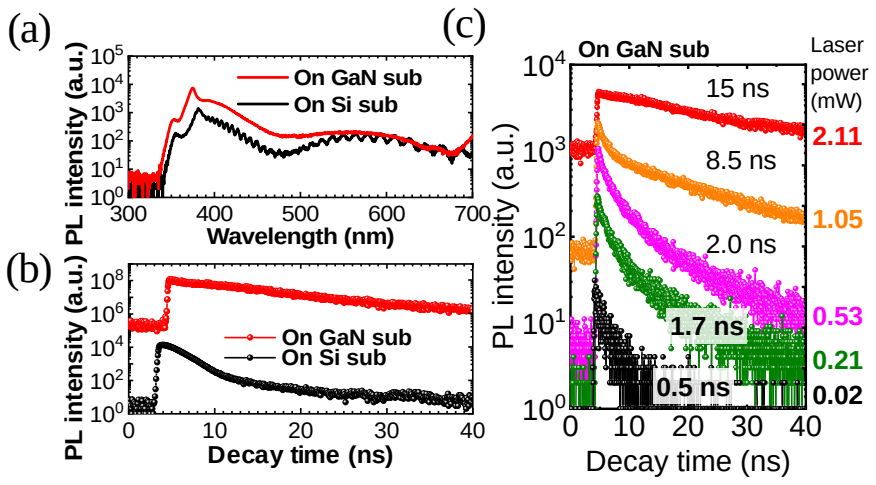

**Fig. 3.** (a) PL spectra and (b) PL decay transients of the GaN-on-GaN and GaN-on-Si structures. (c) PL decay of the GaN-on-GaN structure at different laser powers.

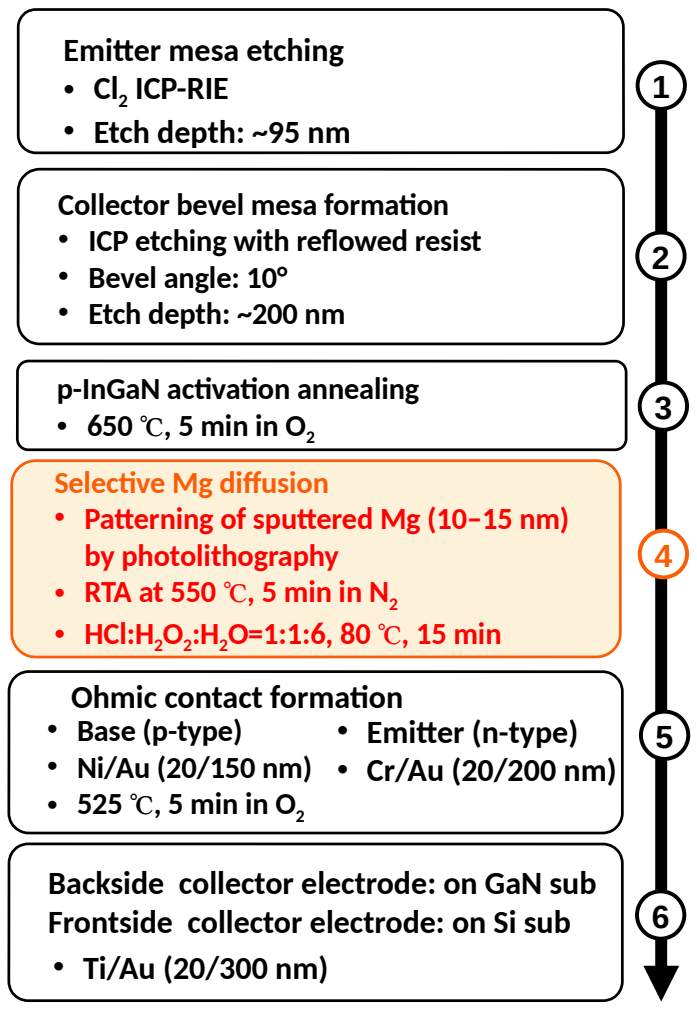

**Fig. 4.** Fabrication sequence for the GaN HBTs, including selective Mg annealing of the exposed p-InGaN base.

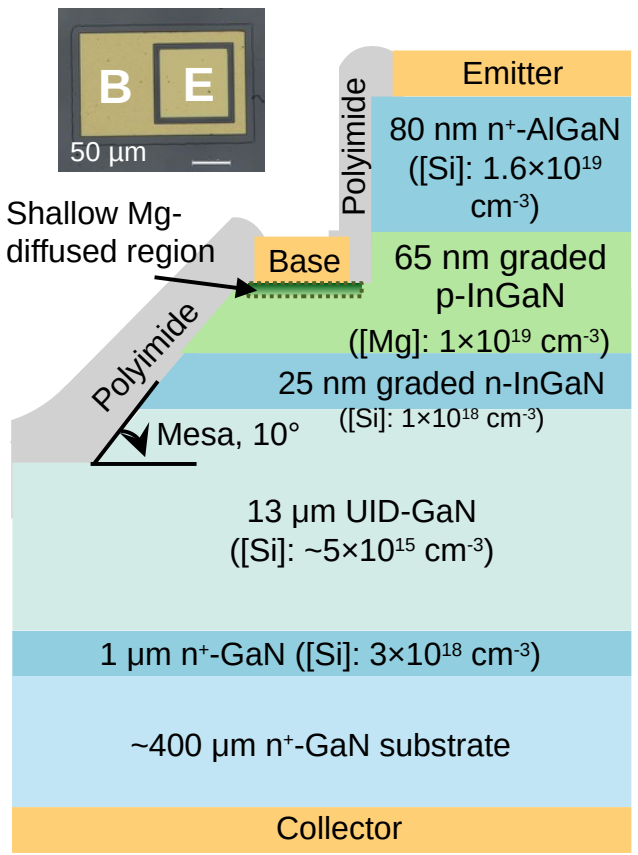

**Fig. 5.** Cross section of the vertical GaN-on-GaN HBT. The inset shows an optical micrograph of the base and emitter contacts.

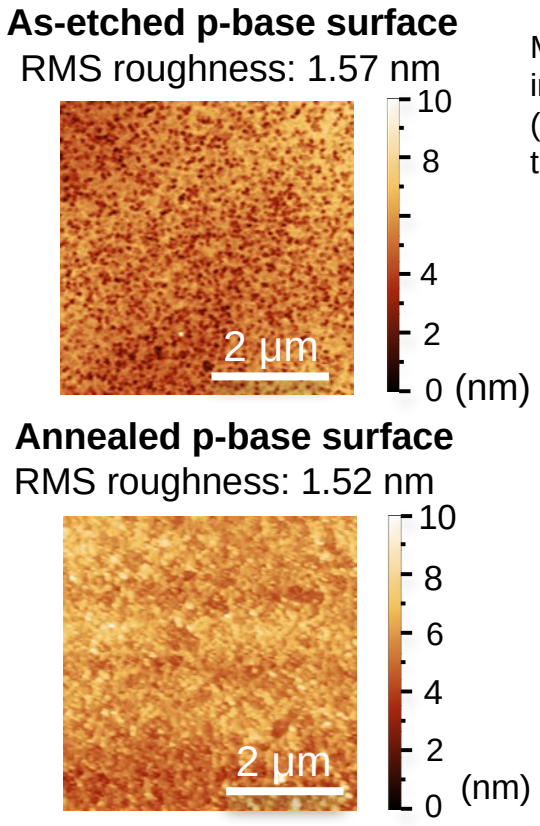

**Fig. 6.** AFM images of the etched p-InGaN base before and after Mg annealing. The RMS roughness was 1.57 and 1.52 nm, respectively, over $5 × 5$ $µm^2$ scan areas.

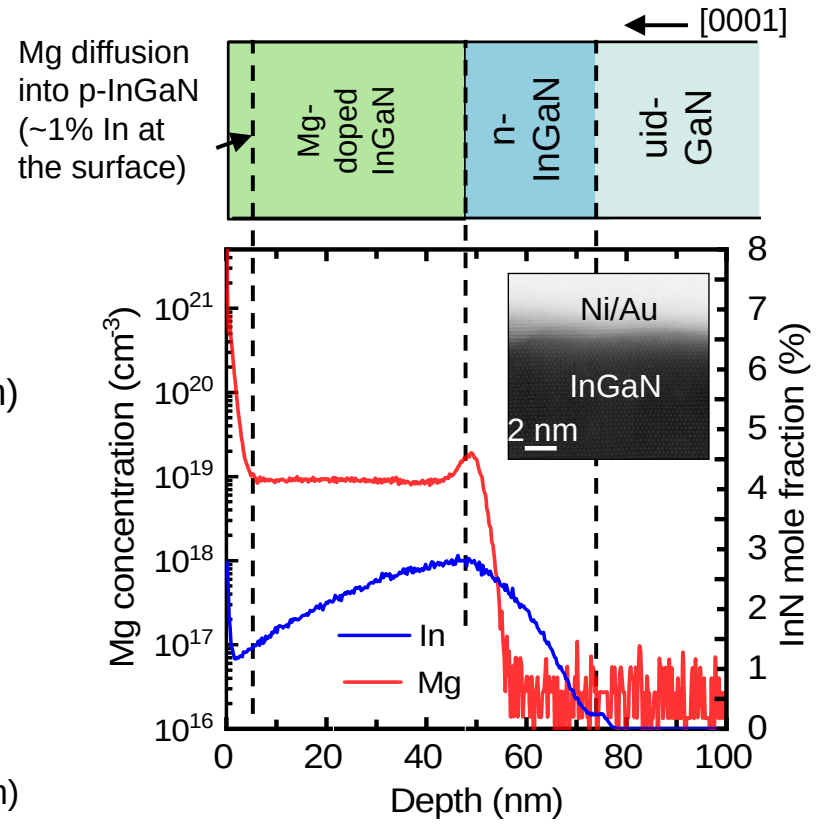

**Fig. 7.** Low-energy SIMS profiles after removing 15 nm of the p-InGaN base by etching and performing Mg annealing. The Mg-enriched region extends ~5 nm below the surface. The inset shows the Ni/Au–InGaN interface.

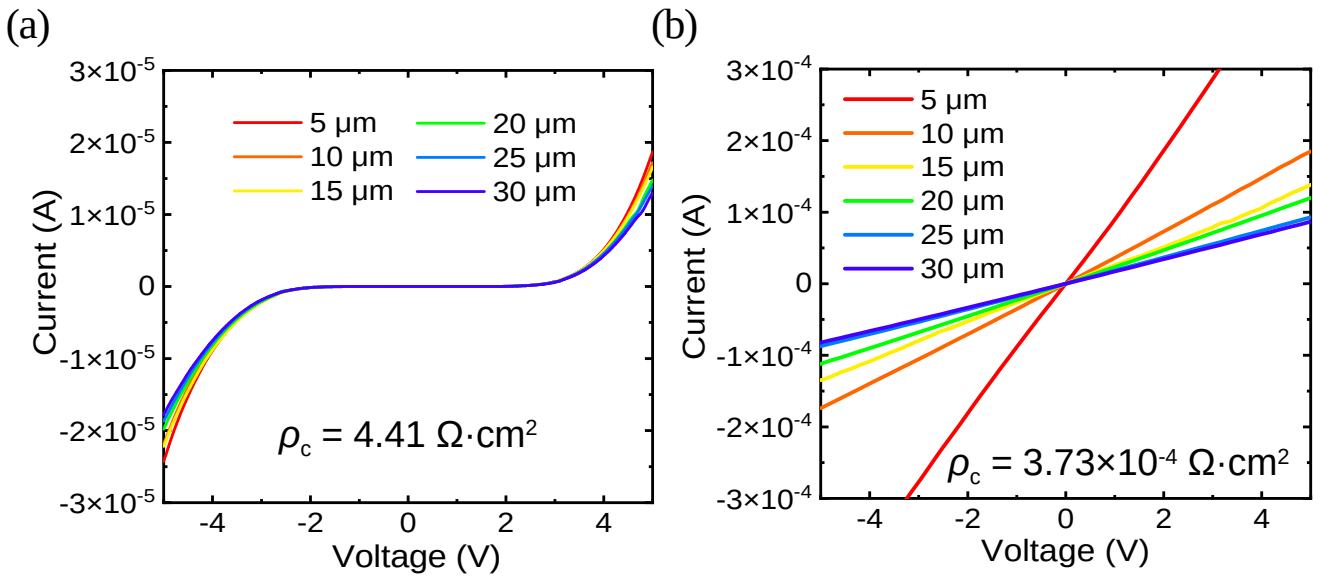

**Fig. 8.** TLM measurements of Ni/Au contacts on the p-InGaN base (a) before and (b) after Mg annealing. The nonlinear response in (a) yields an apparent contact resistivity.

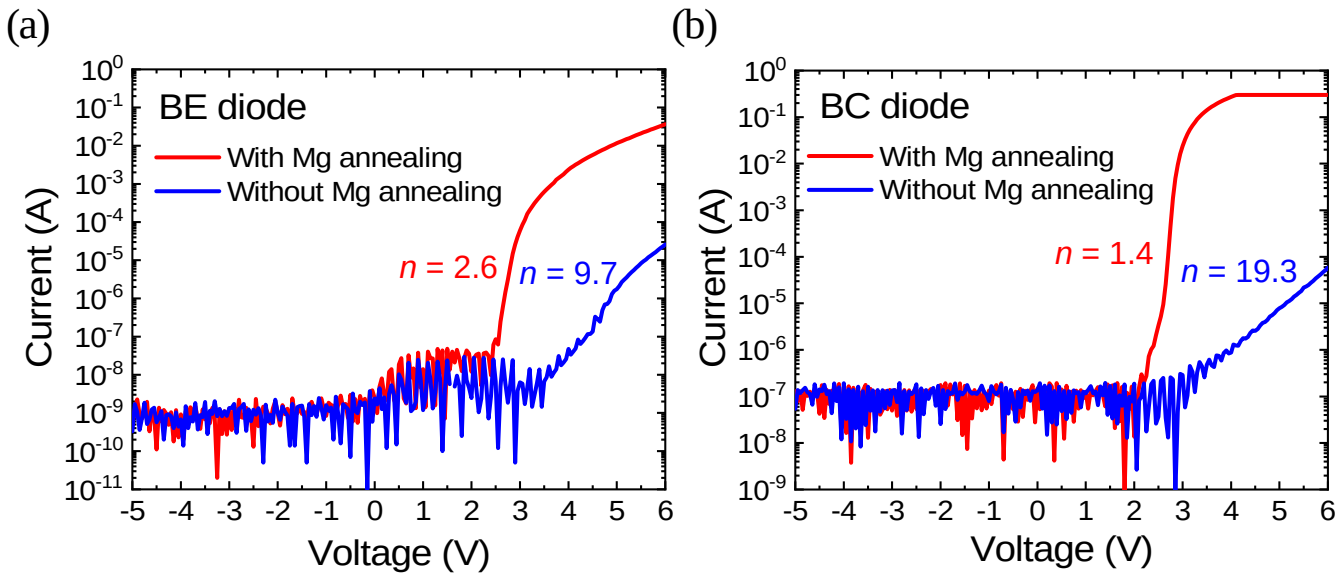

**Fig. 9.** Two-terminal current–voltage characteristics of the (a) base–emitter and (b) base–collector junctions with and without Mg annealing. The labels give the ideality factors.

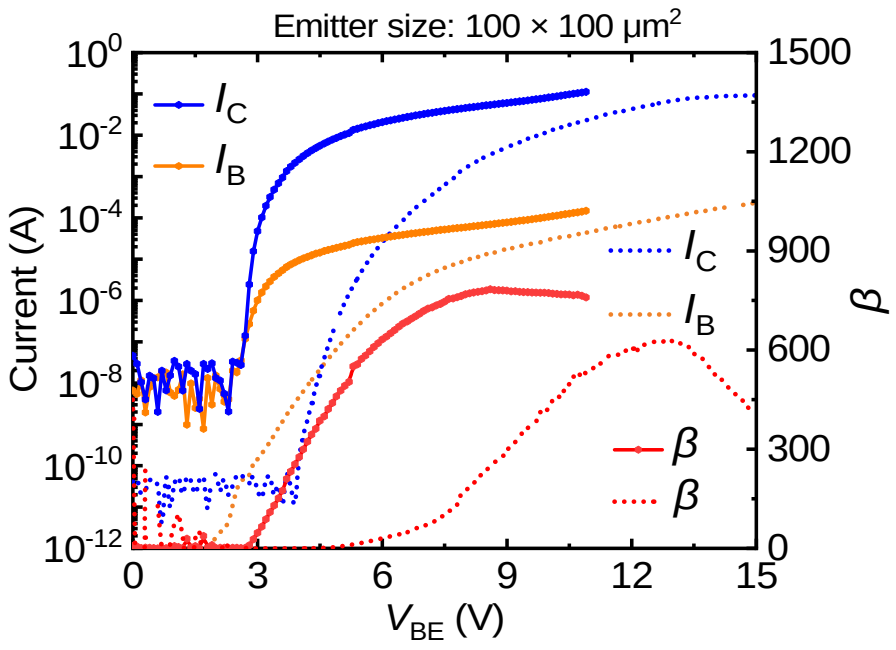

**Fig. 10.** Gummel plots of the vertical GaN-on-GaN HBTs before (broken lines) and after (solid lines) Mg annealing.

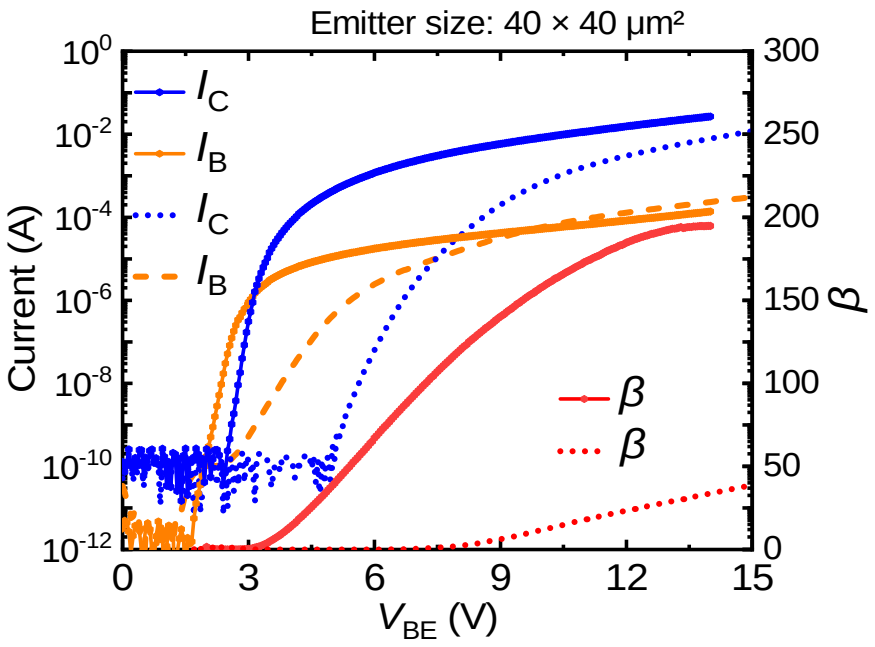

**Fig. 11.** Gummel plots of the quasi-vertical GaN-on-Si HBTs before (broken lines) and after (solid lines) Mg annealing.

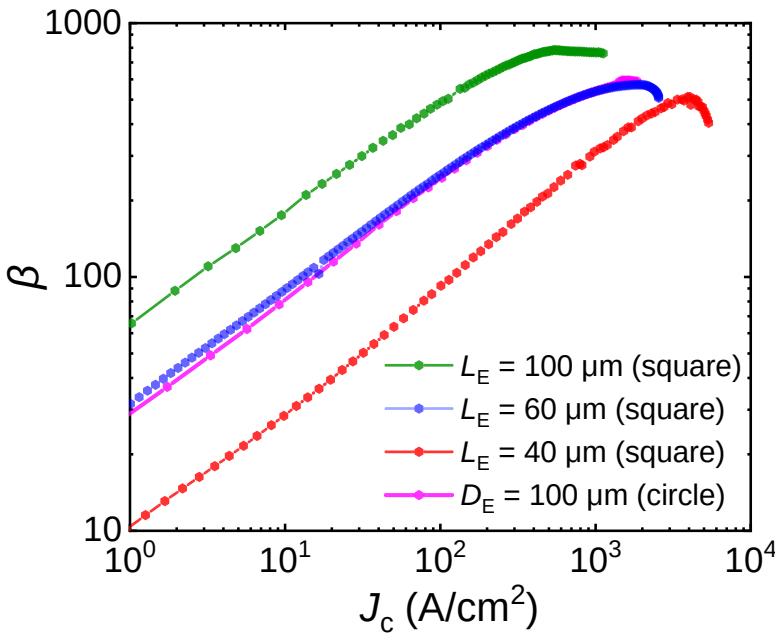

**Fig. 12**. Dependence of the current gain ($β$) of the Mg-annealed GaN-on-GaN HBTs on emitter geometry and collector current density.

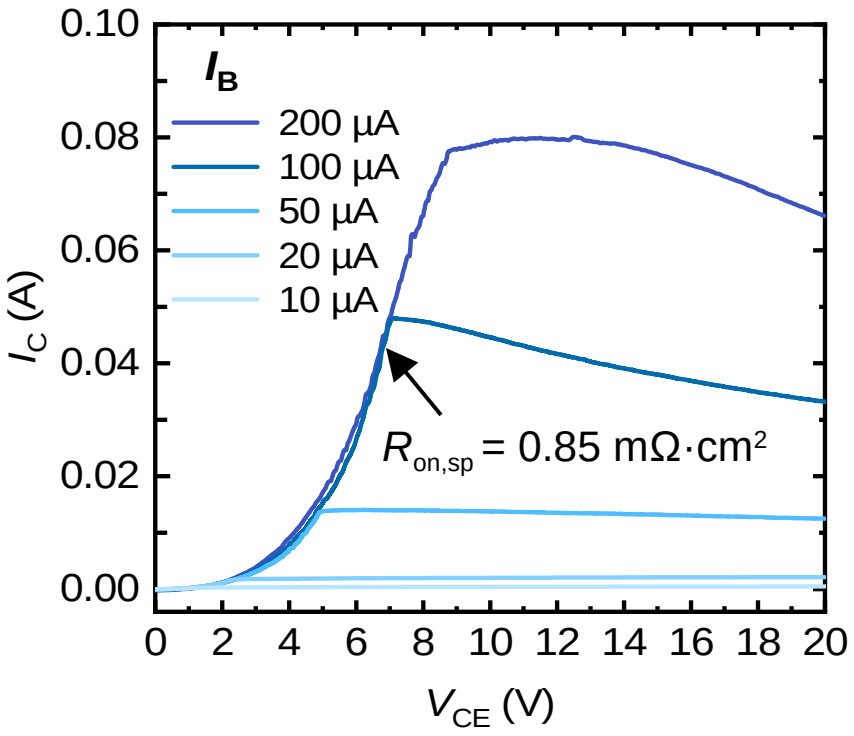

**Fig. 13.** Output characteristics of the Mg-annealed GaN-on-GaN HBT with a 40 × 40 $µm^2$ square emitter.

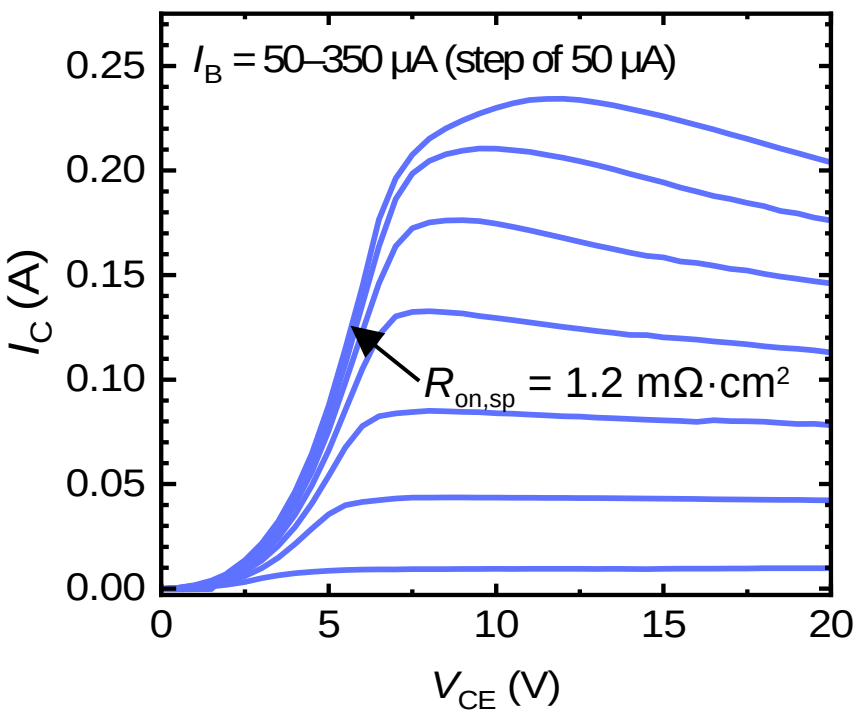

**Fig. 14.** Output characteristics of the Mg-annealed GaN-on-GaN HBT with a 100-µm-diameter circular emitter.

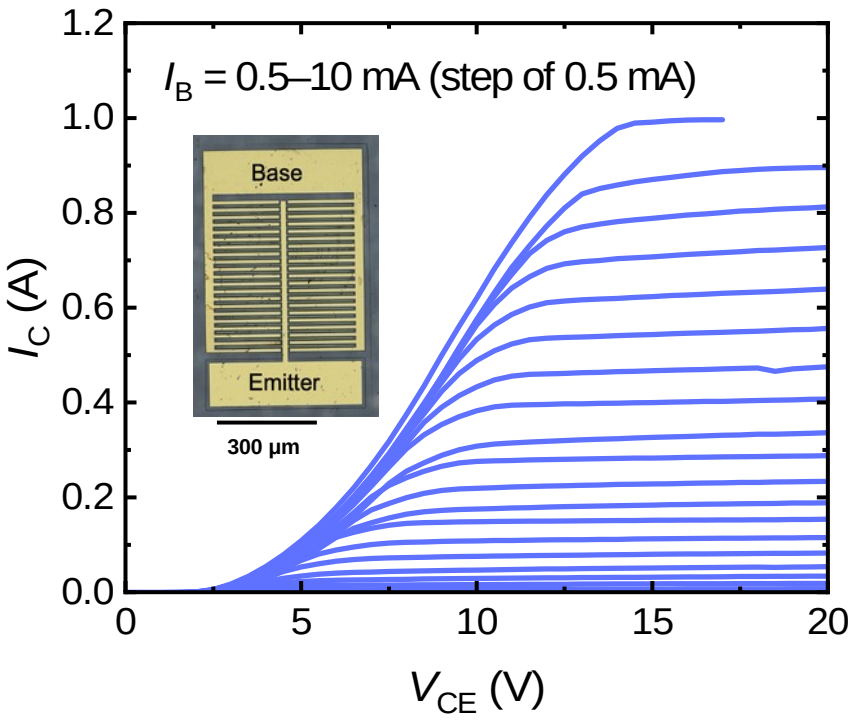

**Fig. 15.** Output characteristics of the Mg-annealed comb-emitter HBT with a total emitter area of 0.056 $mm^2$.

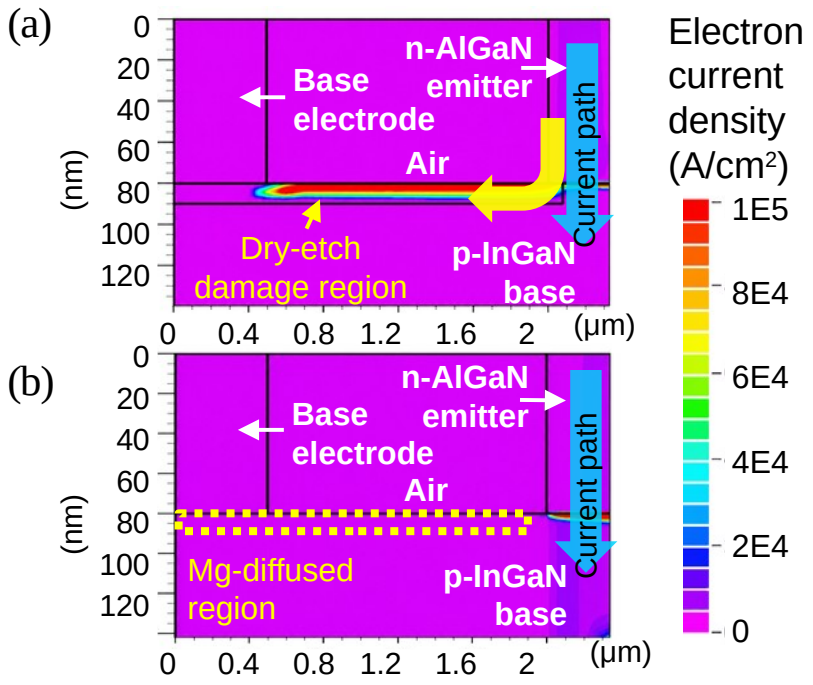

**Fig. 16.** Simulated electron current density near the exposed p-InGaN base (a) before and (b) after Mg annealing.

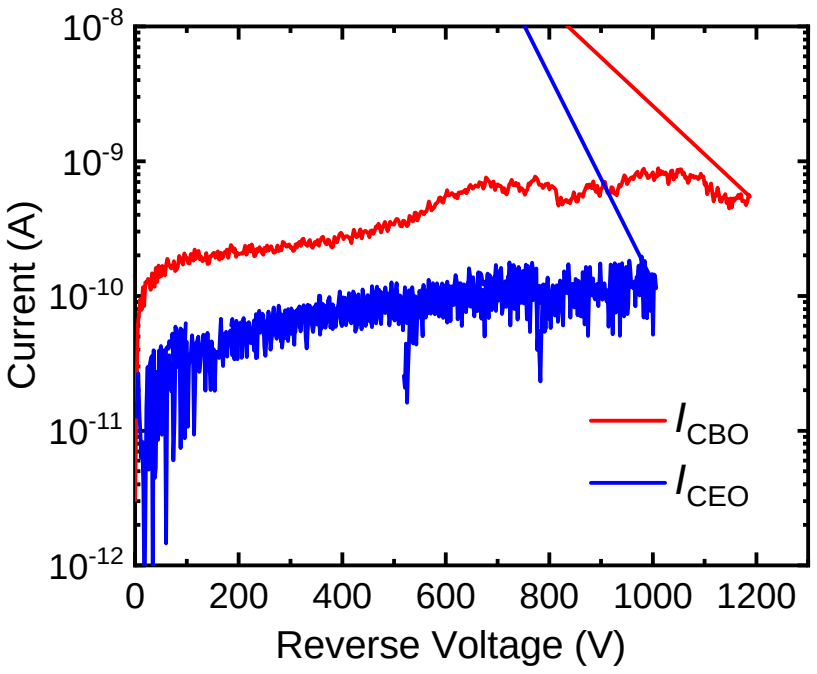

**Fig. 17.** Reverse characteristics of the vertical HBT. Breakdown occurs at $BV_{CBO}$ = 1200 V with the emitter open and $BV_{CEO}$ = 1006 V with the base open.

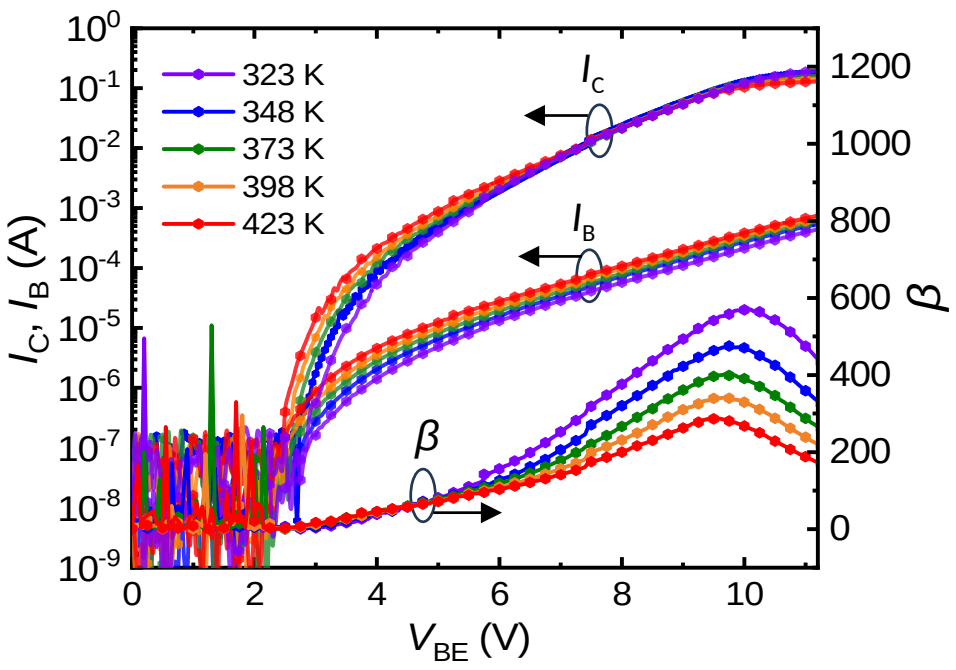

**Fig. 18.** Gummel plots of the Mg-annealed GaN-on-GaN HBT from 323 to 423 K. The peak $\beta$ remains above 200 at 423 K.

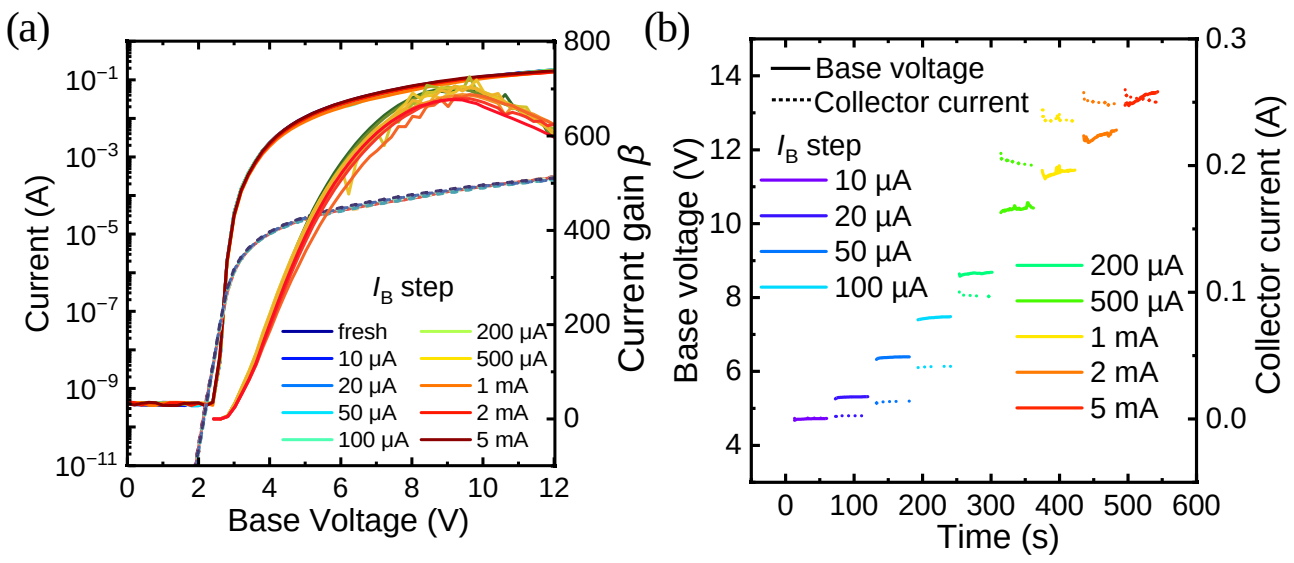

**Fig. 19.** Base-current step stress of a GaN-on-GaN HBT ($L_E$ = 60 µm). (a) $I_C$ (solid), $I_B$ (dashed), and $\beta$ after each step. (b) Base voltage and collector current during stress at $V_{CE}$ = 15 V. Each step lasted 60 s.

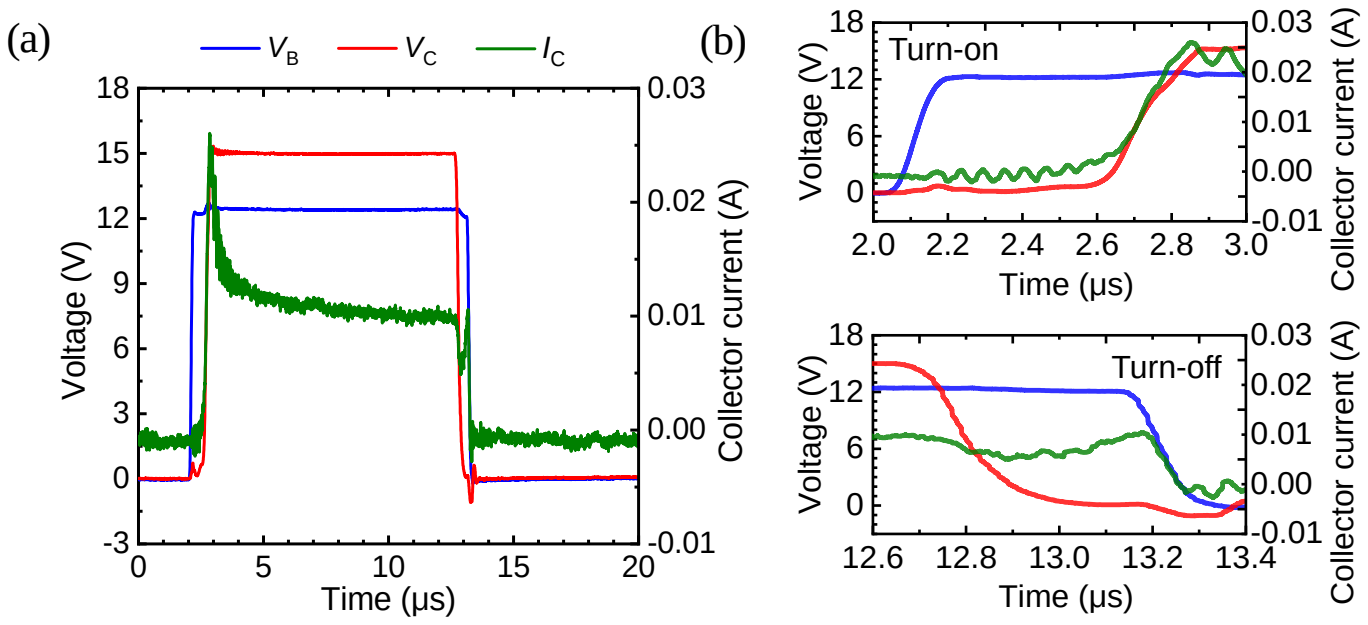

**Fig. 20.** On-wafer pulse response of a GaN-on-GaN HBT ($L_E$ = 60 µm). (a) Base voltage, collector voltage, and collector current during a single pulse. (b) Expanded turn-on and turn-off transients.

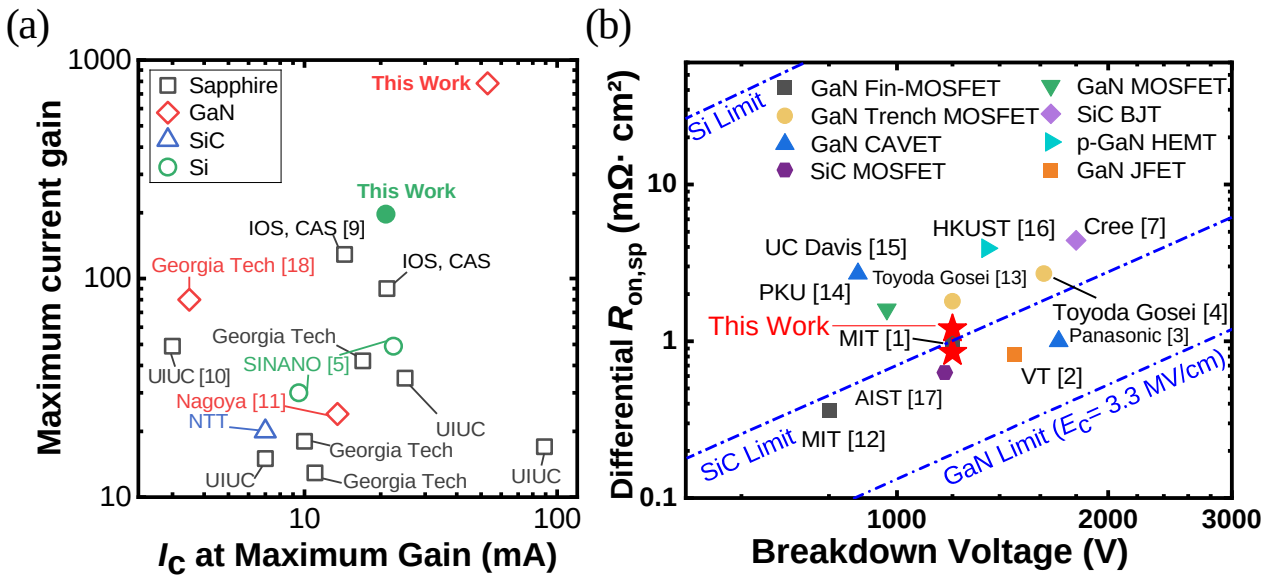

**Fig. 21.** (a) Peak HBT gain by substrate. We use dc gain, whereas [10] and [18] use differential gain. (b) Stars show $BV_{CBO}$ and $R_{on,sp}$ for square (lower) and circular (upper) emitters.

**Table I. Power transistor comparison. GaN HBT metrics span several geometries and use open-emitter breakdown.**

| Device | $R_{on,sp}$ (mΩ·$cm^2$) | $V_{BR}$ (V) | $V_{th}$ (V) | $J_{on,max}$ (kA/$cm^2$) | $I_{on}/I_{off}$ | $\beta$ | Control structure |
|---|---|---|---|---|---|---|---|
| **VERTICAL TYPE** | | | | | | | |
| **GaN HBT (This Work)** | **0.85** | **1200** | **3.1** | **5.3** | $\mathbf{10^{10}}$ | **783** | **Regrowth-free p–n junction** |
| GaN JFET [2] | 0.82 | 1470 | 1.5 | ~3.7 | $10^9$ | N.A. | Regrown p-GaN |
| GaN Trench MOSFET [4] | 2.7 | 1620 | 2 | 1.1 | N.R. | N.A. | MOS |
| GaN CAVET [3] | 1.0 | 1700 | 2.5 | 3.5 | N.R. | N.A. | Regrown p-GaN |
| GaN FinFET [1] | 1.0 | 1200 | 1 | ~5 | $10^{10}$ | N.A. | MOS |
| SiC BJT [7] | 4.4 | 1800 | N.R. | ~0.35 | N.R. | 40 | Regrowth-free p–n junction |
| **LATERAL TYPE** | | | | | | | |
| GaN MOSFET [14] | 1.6 | 967 | 2.8 | 0.3 | $>10^9$ | N.A. | MOS |
| p-gate HEMT [16] | 3.92 | 1344 | 1.6 | N.R. | $>10^8$ | N.A. | Regrowth-free |

**Table I notes.** The HBT on-resistance is differential. For MOSFETs and HEMTs in the ohmic region, $dV/dI ≈ V/I$. The JFET reached 1470 V in avalanche [2]. Current densities use the HBT emitter area, total FinFET area [1] and SiC BJT chip area [7] (~43 A over 3.5 × 3.5 $mm^2$). N.A. = not applicable. N.R. = not reported here.